# Flat Optics for Cooled Infrared Dewars: A Wide-Field-of-View Crystalline Silicon Metalens for MWIR Thermal Imaging

**R. Mazurski[1], J. Engelberg[2], N. Mazurski[1], and U. Levy[1,*]**

*[1]Department of Applied Physics, The Faculty of Science, The Hebrew University of Jerusalem, Jerusalem, Israel, 9190401*
*[2]Department of Electro-optics and Applied Physics, Jerusalem College of Technology, Jerusalem, Israel, 9116001*
**ulevy@mail.huji.ac.il*

## Abstract

The miniaturization of mid-wave infrared (MWIR) imaging systems is fundamentally constrained by the bulk, weight, and material cost of conventional refractive optics. Although dielectric metasurfaces offer an ultra-flat alternative, realizing a monolithic MWIR metalens that simultaneously achieves a wide field of view (FOV) and broadband thermal imaging remains challenging, compounded by the difficulty of characterizing flat optics with cooled infrared cameras. Here, we report the design, fabrication, and experimental validation of a monolithic crystalline silicon (CSi) MWIR metalens centered at $4\ \mu$m, alongside an accessible characterization pipeline built entirely from off-the-shelf catalog optics. By adopting a Chevalier landscape lens architecture tailored to use a cooled camera's internal cold stop as the aperture stop, we realize a compact $6$ mm focal-length, $F/3.6$ system spanning a $30°$ full FOV with inherent $100\%$ cold-stop efficiency. To evaluate the lens without custom cryogenic relay optics, we engineer an infinity-corrected microscopic pupil-imaging relay that conjugates the metalens stop to the internal cold stop of a cooled MWIR camera. Across a broadband $3.83–4.23\ \mu$m window, the metalens achieves an average diffraction efficiency of $\sim 60\%$ and captures passive thermal images of ambient-temperature scenes solely via their self-emission.

# 1 Introduction

The mid-wave infrared (MWIR, 3–5 μm) atmospheric transmission window is essential for passive thermal imaging, molecular spectroscopy, and long-range surveillance. Conventional MWIR imaging systems rely on bulky multi-element refractive assemblies machined from costly, high-density materials such as germanium or chalcogenide glasses. As demand grows for compact, low-mass optical payloads in unmanned aerial vehicles, autonomous platforms, and portable sensors, the size, weight, and multi-element aberration-correction requirements of traditional refractive optics present a major engineering bottleneck.

Dielectric metasurfaces—planar arrays of subwavelength high-index nanostructures—offer a compelling route to flat, lightweight optics by imparting spatially tailored phase profiles within a wavelength-scale thickness. Foundational demonstrations in the visible and near-infrared achieved high numerical apertures and diffraction-limited focusing [1–5], followed by dispersion-engineered nanopillar designs enabling broadband achromatic operation [6–10]. Extending these capabilities into the MWIR has progressed more slowly, largely due to the high aspect ratios required for full $2\pi$ phase coverage at longer wavelengths [11] and the experimental challenges of quantitatively testing flat optics with cooled thermal detectors.

Existing MWIR metalenses remain constrained by a sharp trade-off among aperture size, spectral bandwidth, and field of view (FOV) [12,13]. Early experimental MWIR metalenses demonstrated high on-axis efficiency but suffered from severe chromatic dispersion and narrow angular acceptance [14–16]. Numerous theoretical studies have proposed dispersion-engineered achromatic MWIR metalenses [17–22], yet these designs are restricted to on-axis illumination and small Fresnel numbers (small apertures and short focal lengths) [12,13]. When the aperture stop coincides with the metasurface plane, off-axis monochromatic aberrations—principally coma and astigmatism—rapidly degrade image quality even at modest field angles.

To overcome off-axis aberrations, recent wide-FOV meta-optics have adapted the classical Chevalier landscape lens architecture, placing a physical aperture stop at an optimized distance in front of the metasurface [23–26]. This displaced stop induces controlled pupil wander so that chief rays at different field angles sample distinct spatial regions of the metasurface, suppressing coma and astigmatism across wide angles [25]. While a displaced-stop achromatic MWIR metalens has been explored theoretically [27] and hybrid refractive–metasurface architectures have demonstrated broadband aberration correction at the expense of system compactness [28,29], an experimentally validated, monolithic wide-FOV MWIR metalens suitable for passive thermal imaging has remained elusive.

A recent study presents a metalens array solution for MWIR imaging [30]. A different linear phase is added to each metalens, so that each sub-aperture and corresponding sub-area of the sensor views a different part of the overall FOV. Each sub-FOV is small enough so that the off-axis aberrations are not detrimental. The advantage of this scheme is that it removes the need for a displaced external stop. The disadvantages are that the aperture is limited, and baffling is needed between the metalens array and the sensor. While this approach may be advantageous in other spectral bands, our architecture is better suited to the MWIR, where cooled cameras typically incorporate an internal cold stop. Our design directly leverages this existing stop to correct off-axis aberrations.

Equally critical—and rarely addressed—is the optical characterization bottleneck in the thermal infrared. Standard visible-light modulation transfer function (MTF) relay setups [31,32] break down in the MWIR for two reasons: (a) uncooled $300$ K laboratory background radiation enters the camera whenever the magnifying relay's output numerical aperture (NA) is smaller than the acceptance NA defined by the camera's internal cold stop, degrading the signal-to-noise ratio (SNR); and (b) mismatch between the relay exit pupil and the internal cold stop causes severe off-axis vignetting, turning the cold stop into an unintended field stop. Resolving this pupil mismatch normally requires expensive, custom-machined cryogenic relay optics [33,34].

Here, we address both the optical design and characterization challenges by demonstrating a monolithic crystalline silicon (CSi) landscape metalens operating across $3.83$–$4.23\ \mu$m ($\lambda_0 = 4.0\ \mu$m), evaluated via a reproducible testing pipeline constructed entirely from off-the-shelf catalog components. The metalens achieves a $6$ mm effective focal length (EFL), $F/3.6$, and $30^\circ$ full FOV using a displaced front aperture stop positioned to coincide with the internal cold stop of a cooled MWIR camera dewar. For testing, we use an infinity-corrected microscope assembly paired with a ZnSe pupil-imaging relay lens. The test optics conjugate the metalens aperture stop directly onto the internal cold stop of a cooled FLIR Neutrino LC camera, suppressing stray thermal background and eliminating vignetting across the entire FOV.

Finally, we validate the practical imaging capability of this ultra-compact system by capturing real-time thermal scenes formed solely by the targets' ambient self-emission.

# 2 Design

To target practical MWIR imaging requirements, we designed a monolithic CSi metalens with a 6 mm effective focal length (EFL), an F-number of 3.6, and a 30° full field of view (FOV). The optical prescription was optimized across a 400 nm spectral bandwidth, centered at $\lambda_0 = 4.0\ \mu$m ($10\%$ fractional bandwidth), a window well suited for passive day/night thermal imaging when paired with a standard bandpass filter. To suppress off-axis monochromatic aberrations in a single planar element, we adopted the Chevalier landscape lens configuration [35] , originally formulated for diffractive singlets by Buralli and Morris [24] and subsequently extended to wide-angle metasurface doublets [36–38] and single-layer landscape metalenses [25,26,39] . Placing the aperture stop ahead of the metasurface enables direct integration inside a cooled MWIR detector dewar, where the camera's existing cold stop serves simultaneously as the landscape aperture stop [Figure 1(a)].

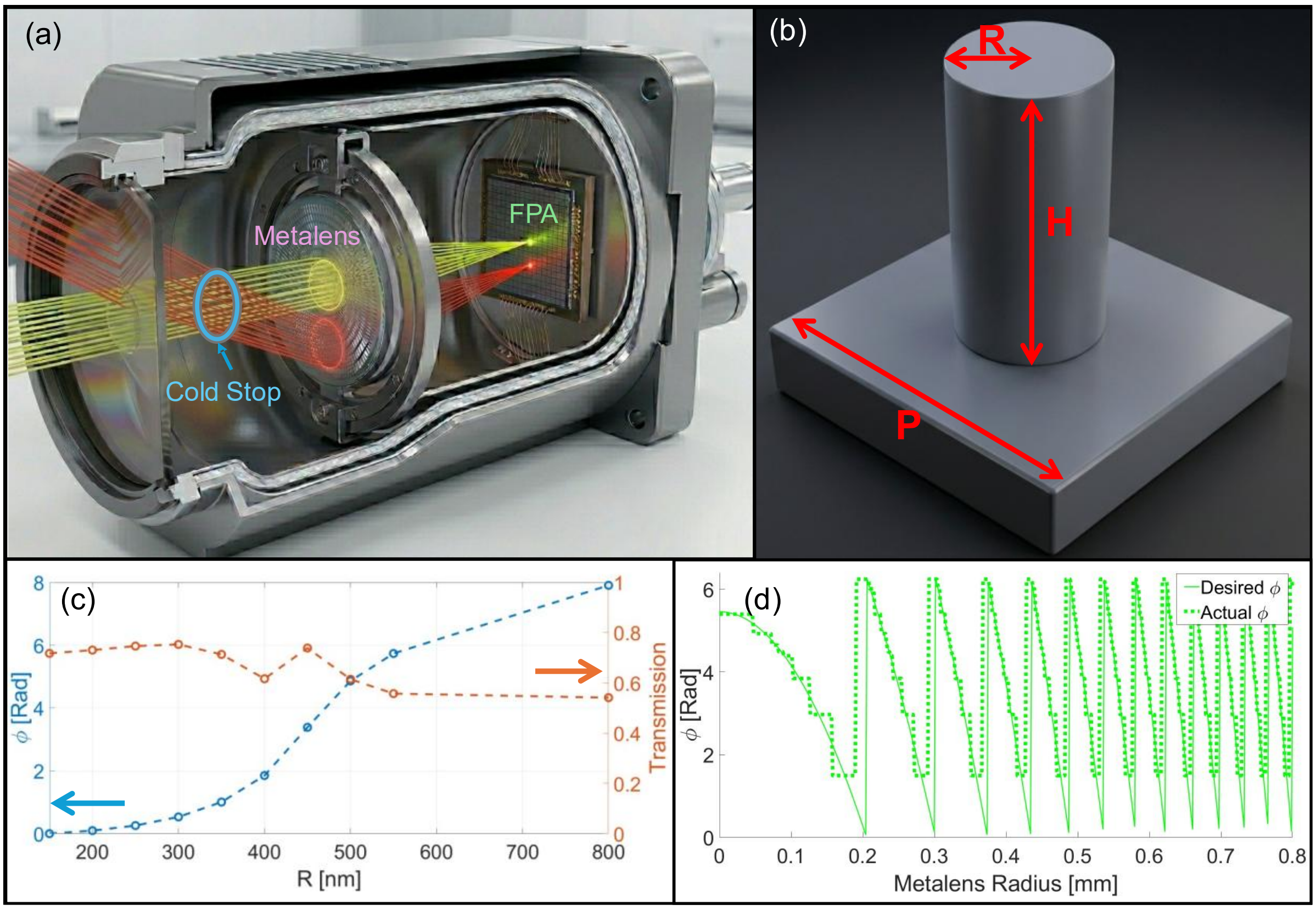

*Figure 1: (a) Sketch of a landscape-type metalens system inside the dewar of a cooled thermal-imaging camera. (b) Nanostructure illustration of truncated silicon waveguides comprising the basic building block of the metalens, all with*

*constant period ($P = 1.84\ \mu m$) and height ($H = 2.75\ \mu m$), with varying radii ($150\ nm \leq R \leq 800\ nm$). (c) FDTD-simulated phase ($\phi$) and transmission of the selected nanostructures (transmission > 50%) at the central wavelength ($\lambda = 4\ \mu m$). (d) Optimized desired phase function (continuous) and the actual (dashed) discrete phase achieved by the chosen nanostructures at the nominal wavelength. The phase is shown only for half the metalens aperture to aid in visualization.*

While the landscape architecture effectively suppresses coma and astigmatism, it introduces two well-known design trade-offs. First, off-axis pupil wander requires the physical metalens clear aperture ($3.2$ mm diameter, i.e., $1.6$ mm radius) to be oversized relative to the $1.67$ mm stop diameter to avoid vignetting at $\pm 15^\circ$. Second, under polychromatic illumination, separating the stop from the diffractive surface introduces lateral chromatic aberration that scales linearly with the stop-to-metalens distance [23,25,26]. Positioning the stop closer to the metalens than the classical monochromatic front-focal-plane position balances off-axis monochromatic aberrations against lateral chromatic dispersion while reducing the overall optical track length [23] (further optimization details are provided in the Supplementary Material).

To implement the macroscopic phase profile physically, we constructed a subwavelength meta-atom library consisting of monolithic CSi cylindrical nanopillars etched into a crystalline silicon substrate. CSi offers negligible optical absorption across $3.8$–$4.2\ \mu$m, alongside a high refractive index $n \approx 3.42$, enabling strong optical confinement within high-aspect-ratio truncated waveguides. Using Ansys Lumerical finite-difference time-domain (FDTD) simulations with periodic boundary conditions, we swept pillar radii $R$ from $150$ nm to $800$ nm ($0.3$–$1.6\ \mu$m diameter) at a fixed lattice period $P = 1.84\ \mu$m and etch height $H = 2.75\ \mu$m [Figure 1(b)]. The resulting lookup table provides full $2\pi$ phase coverage at $\lambda_0 = 4.0\ \mu$m while maintaining $> 50\%$ single-interface transmission across all selected geometries [Figure 1(c)].

Macro-scale ray-tracing and polychromatic phase optimization were performed in Code V, yielding an optimal stop-to-metalens separation of $2.0$ mm to balance off-axis monochromatic and lateral chromatic aberrations across the $30^\circ$ FOV. The resulting rotationally symmetric, radially varying phase profile was discretized onto the $1.84\ \mu$m square lattice by matching the target phase at each grid coordinate to the nearest available pillar radius in our $4.0\ \mu$m FDTD library [Figure 1(d)].

# 3 Testing

To experimentally evaluate the spatial and spectral performance of the fabricated all-Si metalens, a custom optical characterization suite was constructed utilizing off-the-shelf catalog components, providing a reproducible testing pipeline, as shown in Figure 2(a). Illumination was delivered via a tunable MirCat MWIR laser source (Daylight Solutions), which was swept across 41 discrete wavelengths spanning a 3.83–4.23 μm range, governed by the laser's emission boundaries (hence the slight difference with respect to the design range of 3.8–4.2 μm). We used the high-power laser, instead of a broadband blackbody source, due to SNR constraints. The laser output was coupled into a multimode fiber (Thorlabs MF21L1) and subsequently collimated using a commercial broadband achromatic doublet lens (Thorlabs AC254-200-E), generating a well-defined plane wave to illuminate the polished backside of the metalens. An image of the metalens in its test mount is shown in Figure 2(b), and SEM images of the fabricated metalens are shown in Figure 2(c,d).

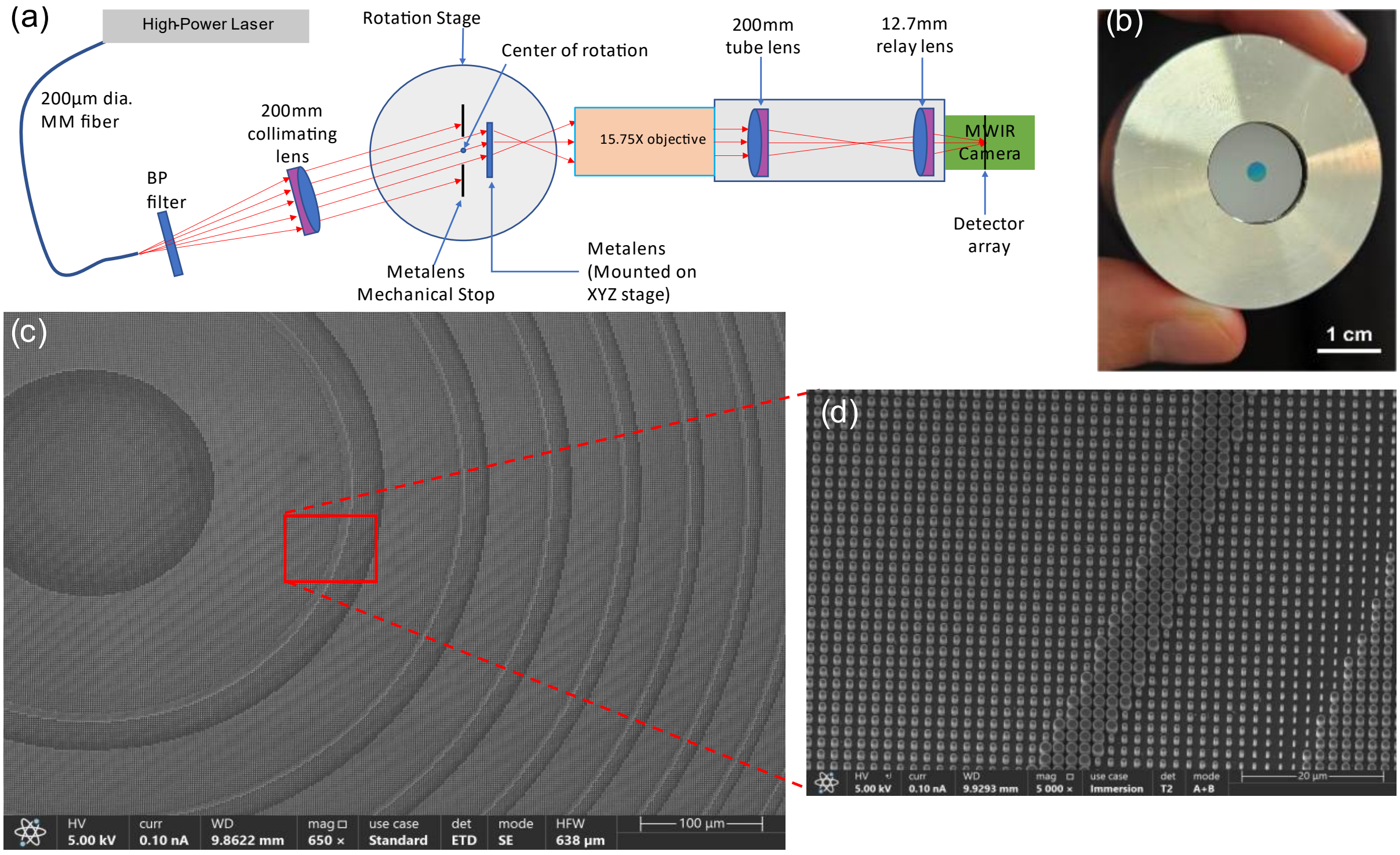

*Figure 2: (a) Measurement setup sketch. (b) Mechanical holder for the metalens and the aperture stop. (c, d) SEM image and inset of the fabricated metalens (respectively) showing the large-scale $2\pi$ phase-zone periodicity and the shapes of the fabricated nanostructures.*

The resulting point spread function (PSF) formed at the focal plane of the fabricated metalens was then magnified and imaged onto an MWIR test camera (FLIR Neutrino LC) using a custom-built magnifying relay (microscope) assembly. The magnification is necessary to allow sufficient sampling of the PSF by the camera pixels. This imaging train consists of an aspheric singlet (Thorlabs AL72512-E1) operating as the microscope objective, followed by an achromatic doublet (Thorlabs AC254-200-E) acting as the tube lens.

This PSF-based scheme with a magnifying relay system is fairly standard in MTF measurement systems for the visible to short-wave infrared (VIS-SWIR) spectral ranges [31]. However, when using this method in the thermal spectral range, two problems are encountered: (a) The output NA of the relay system (equal to the NA of the lens under test divided by the relay magnification) is small compared to the camera NA determined by the cold stop. This means low cold stop efficiency (CSE), i.e., substantial background thermal radiation will reach the focal plane array (FPA), reducing the SNR of the measured PSF [32]. (b) The field of view of the test system in the lens-under-test focal plane will be very limited, as a result of ray vignetting by the cold stop (which now acts as a field stop, since the limiting aperture on-axis is that of the microscope objective). These problems are illustrated in Figure 3(c).

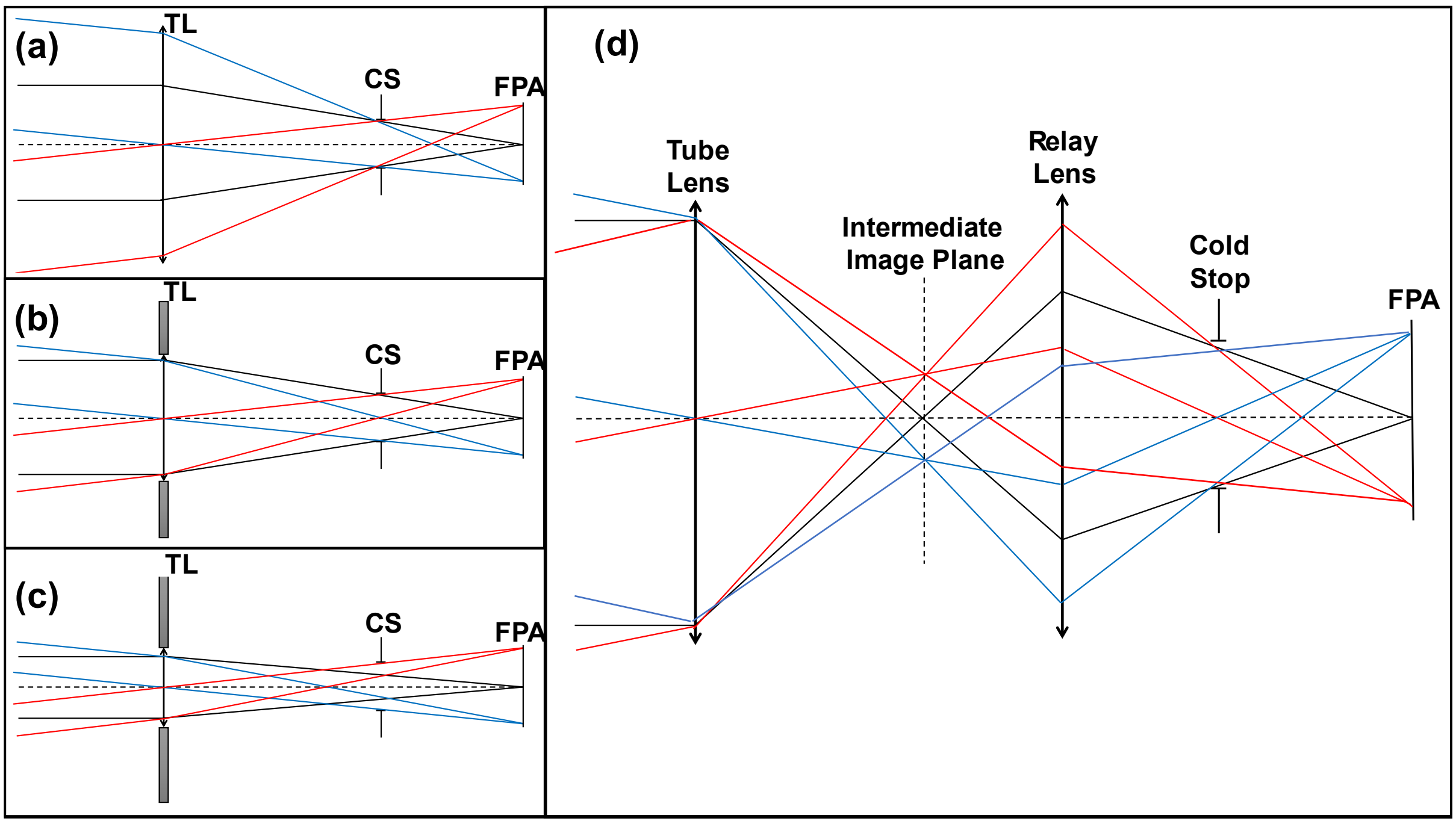

*Figure 3: Cold stop efficiency (CSE) illustration. (a) 100% CSE on- and off-axis. (b) 100% CSE on-axis and 50% CSE off-axis. (c) 50% CSE on-axis and 25% CSE off-axis. (d) 100% CSE over the entire FOV achieved by using relay lens.*

The first issue, of reduced CSE, can be mitigated by using a thermal camera with as high an F/# as possible. In our case we used an F/5.5 camera. The second issue, of limited FOV, can be addressed using pupil imaging of the cold stop [33]. This is done by using an additional relay lens following the magnifying relay (this relay can also have some magnification, but that is not its primary purpose), as illustrated in Figure 3(d). The pupil imaging relay serves a dual function: It images the intermediate image of the PSF from the first relay image plane onto the FPA, and it also images the exit aperture of the objective onto the cold stop (which is approximately equivalent to imaging the exit aperture of the lens under test onto the cold stop). For the relay lens we used an additional ZnSe aspheric singlet lens, identical to the one used for the microscope objective (Thorlabs AL72512-E1).

Using the above test setup, we measured PSFs at 41 different wavelengths. These PSFs were then summed computationally to obtain a polychromatic PSF, which was subsequently analyzed. To ensure quantitative accuracy, the optomechanical setup was calibrated: The baseline PSF and MTF were validated by characterizing a benchmark commercial refractive lens under identical illumination conditions, while the magnification of the microscope train was determined using a calibration sample of known physical dimensions.

Beyond PSF and MTF characterization, the experimental setup was configured to evaluate the spectral diffraction efficiency, total transmission, and focusing efficiency following established methodologies [26]. To establish the baseline incident optical power, the beam from the collimator was directed through a reference aperture stop directly onto a power meter, integrating the signal over several seconds at each wavelength to mitigate temporal intensity fluctuations. To evaluate the total optical transmission of the metalens, the power meter was positioned in close proximity to the rear surface of the metalens to collect the full transmitted power, including higher diffraction orders. The reported transmission values are normalized to the optical power entering the CSi metalens after Fresnel reflection losses at the first air-CSi interface (70% transmission, taken as constant over our spectral range), enabling comparison with the simulated nanostructure transmission values of Figure 1(c). These normalized values correspond to the transmission that could be achieved by applying an antireflection (AR) coating to the polished input surface of the metalens, since a high-quality commercial AR coating over our design spectral range can have a single-surface transmission that exceeds 99% [40]. The diffraction efficiency was determined by integrating the intensity values within the focal region of interest (ROI) of the captured PSF images and normalizing them against the incident power. The incident power was measured by integrating the intensity values in the captured camera image, with the metalens and objective lens removed, but with the metalens aperture in place, so that all the light passing through the aperture was focused on the camera by the tube lens. Here too, the incident optical power was normalized in the same manner as the transmission. Finally, the focusing efficiency (defined as the fraction of light transmitted through the metalens that is focused to the design diffraction order) was calculated as the ratio of diffraction efficiency to total transmission [25].

# 4 Results

To evaluate the optical performance and wavefront-shaping fidelity of the fabricated CSi landscape metalens, we first characterized the PSF at the focal plane across the targeted mid-wave infrared spectrum. The experimental profiles were benchmarked against comprehensive simulations that modeled the entire optical train, explicitly accounting for the phase transformations of both the metasurface and the off-the-shelf relay microscopy system. The simulations were performed using Zemax OpticStudio optical design software. Quantifying the PSF and its cross-sectional profiles across the 3.83–4.23 µm band provides direct insight into the operation of the fabricated metalens under broadband illumination.

Figure 4 illustrates a side-by-side comparison between the simulated (a-d) and experimentally captured (e-h) broadband 2D PSFs at multiple field angles, with their corresponding 1D Line Spread Functions (LSFs). The measured 2D profiles closely resemble the simulated ones, successfully demonstrating high performance on-axis and at small field angles, while balancing the off-axis monochromatic and chromatic aberrations via the optimized higher-order phase coefficients. The LSF insets provide a clear comparison with the diffraction limited performance and further confirm that the fabricated metalens performance follows the simulation trend.

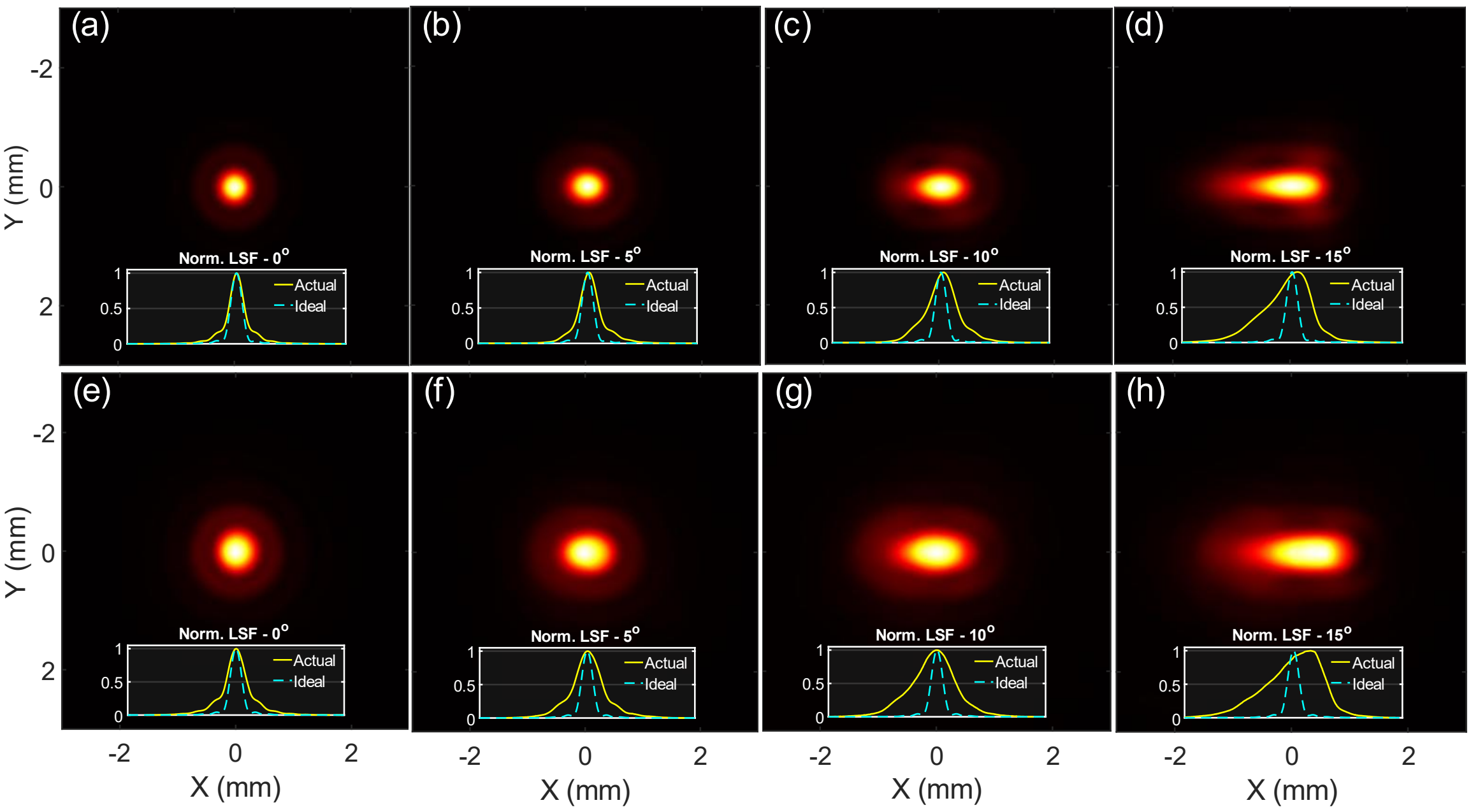

*Figure 4: Comparison of focal plane intensity distributions at multiple field angles. Simulated (a-d) and measured (e-h) 2D normalized broadband PSFs at field angles of $0°, 5°, 10°, 15°$ (respectively) with the corresponding normalized x-direction LSFs compared to the ideal diffraction-limited LSF in the insets.*

However, while the experimental profiles closely mimic the spatial distribution of the simulated baseline, an exact numerical fit is not observed. This departure from the idealized model is attributed to a combination of physical measurement tolerances. These include centration and tilt tolerances between optical elements, a minor uncertainty in the exact magnification factor of the multi-element Thorlabs microscope assembly, and temporal intensity and modal fluctuations inherent to the tunable laser. Furthermore, because the FLIR Neutrino LC utilizes an integrated Stirling closed-cycle cryocooler to maintain detector sensitivity, high-frequency mechanical micro-vibrations from the cooler impose a subtle spatial blurring artifact onto the FPA during integration frames. When combined with ambient thermal fluctuations and localized background radiative noise from the laboratory environment, these factors cumulatively broaden the experimental noise floor, accounting for the minor smoothing observed in the measured profiles compared to the noise-free simulations.

Figure *5* compares the measured and simulated performance of the fabricated metalens in more detail. As demonstrated by the polychromatic tangential and sagittal MTFs in Figure *5*(a, b) (respectively), across various field angles, the experimental data exhibit strong qualitative agreement with the simulated profiles. In addition, the field-dependent full-width at half-maximum (FWHM) and Strehl ratio profiles in Figure *5*(c, d) (respectively) confirm good

agreement in the overall trends. Furthermore, spectral characterization in Figure *5*(e) reveals robust broadband operation, where the measured transmission and diffraction efficiencies maintain a stable average response across the target wavelength range, and closely align with the simulations. The fluctuations in measured transmission and efficiency are due to laser power instability, exacerbated by reference and sample sweeps being acquired sequentially.

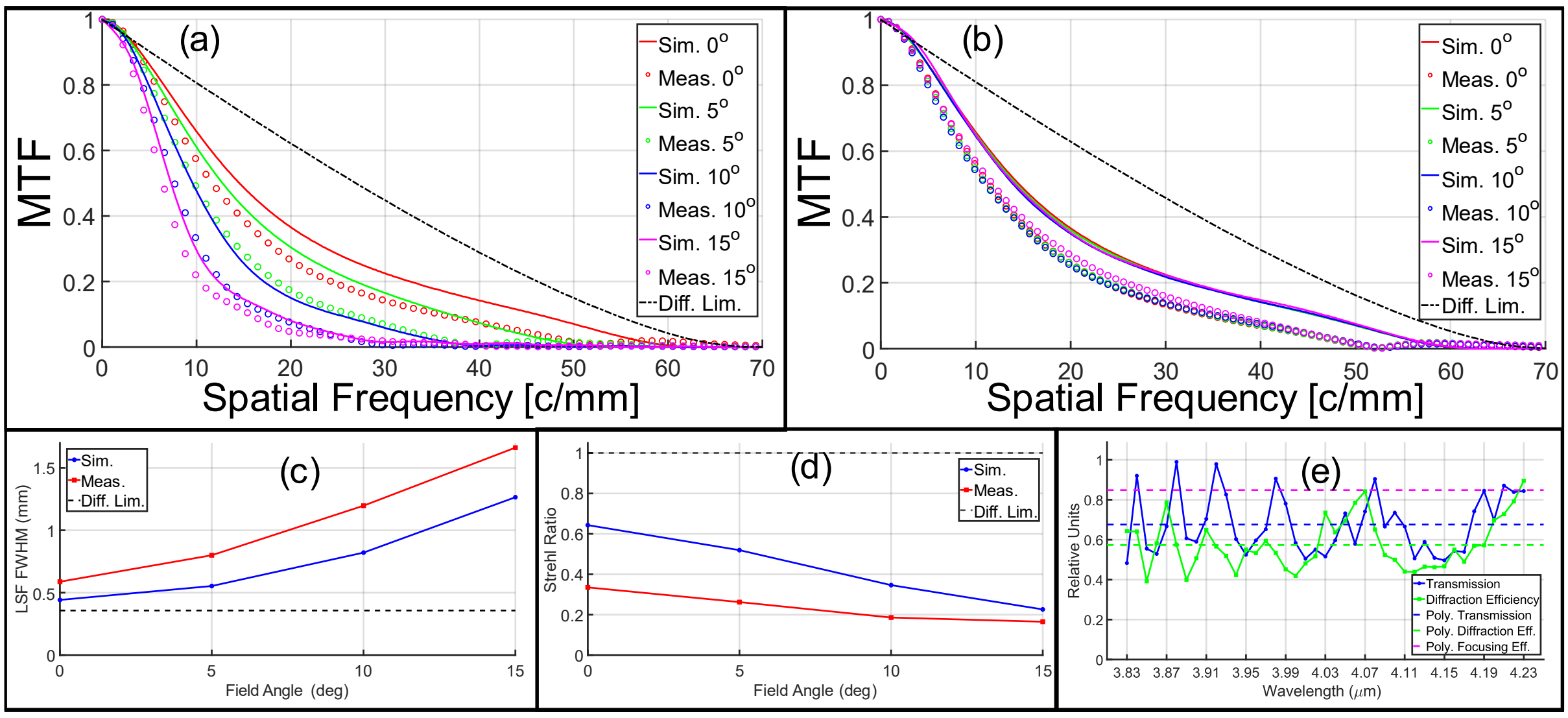

*Figure 5: Performance of the fabricated metalens. (a, b) Polychromatic tangential and sagittal MTFs (respectively) comparing measured data (markers) with simulated curves (solid lines). Each color corresponds to a different field angle. Black dashed lines represent diffraction-limited MTFs. (c, d) FWHM and Strehl ratio (respectively) vs. field angle. Comparison between simulation (blue) and measurement (red). Black dashed lines represent diffraction-limited performance. (e) Measured transmission $T$ (blue) and diffraction efficiency $\eta$ (green) as a function of wavelength, together with the average overall polychromatic values given by the dashed lines. The polychromatic focusing efficiency $\eta_f$ (magenta dashed line) was calculated using the relation $\eta = T\eta_f$ [25].*

Small discrepancies in efficiency and transmission are likely due to laser power fluctuations and fabrication tolerances. Microstructural deviations introduced during the lithography and reactive-ion etching stages—such as slight nanopillar under-etching, sidewall verticality errors, surface roughness and spatial variance in the aspect ratios—disrupt the local phase mapping, scattering a fraction of the incident energy into the higher-order diffraction fields.

Following complete optical characterization, the practical imaging capabilities of the metalens were evaluated by capturing ambient-temperature scenes. A relay optical setup—utilizing the same relay lens as the characterization testbed (Thorlabs AL72512-E1)—was deployed to project the intermediate focal plane of the metalens onto the FPA of the MWIR camera. This relay optics scheme was required to accommodate the physical housing constraints of the camera, whose minimum mechanical back focal distance (i.e., dewar length) exceeds the focal length of the metalens (which was originally designed for in-dewar integration using the cold stop as the front aperture stop). Comprehensive optical layouts, lens prescriptions and performance of this imaging assembly are detailed in the Supplementary Material (Figure S7). Figure 6 demonstrates thermal imaging by our metalens (with the addition of the relay lens system) of hot water being poured into a room-temperature glass container. To eliminate optical artifacts resulting from mechanical positioning tolerances relative to the cold stop and FPA, a baseline background frame (Figure 6(e)) was subtracted from the raw acquisitions (Figure 6(a-d)), yielding high-contrast images (Figure 6(f-i)).

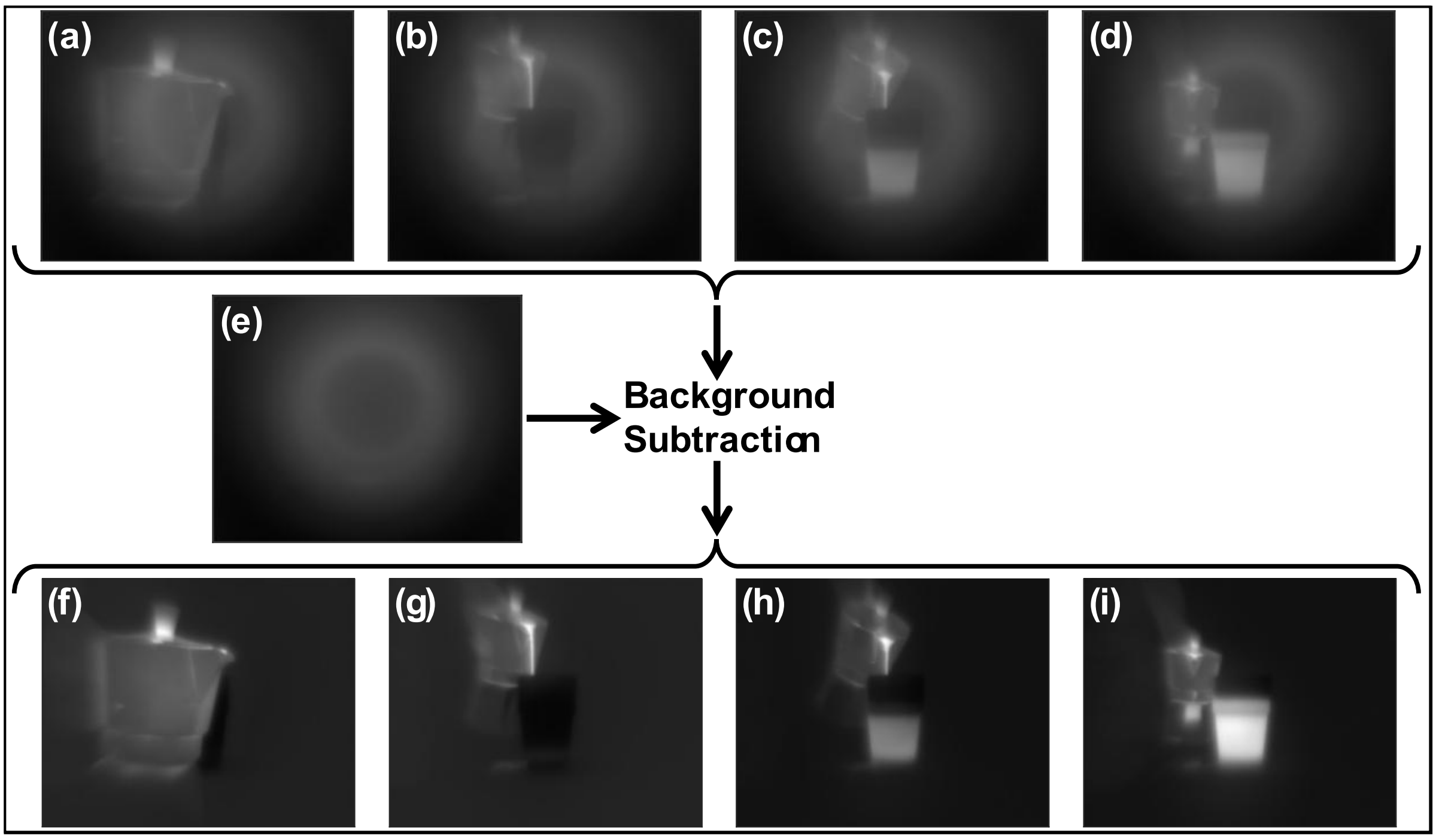

*Figure 6: Metalens room-temperature thermal images. (a-d) Raw images captured by the imaging relay system. (e) Background scene image, used for background subtraction. (f-i) Background-subtracted images corresponding to (a-d), respectively.*

# 5 Discussion

The realization of a monolithic, wide-FOV crystalline silicon metalens addresses two major obstacles separating infrared meta-optics from practical deployment: wide-angle polychromatic aberration control in a single planar element and cold-stop-compatible characterization with cooled MWIR cameras. By employing a Chevalier landscape lens architecture with a $2.0$ mm stop-to-metalens separation, we suppressed off-axis coma and astigmatism across a $30°$ full FOV while keeping lateral chromatic dispersion manageable over a $10\%$ fractional bandwidth ($3.83–4.23\ \mu$m). Crucially, locating the aperture stop ahead of the metasurface aligns naturally with the mechanical architecture of cooled MWIR detector assemblies, allowing the internal dewar cold stop to serve directly as the system aperture stop with $100\%$ cold-stop efficiency and minimal axial footprint [Figure 1(a)].

*Table 1. Comparison of representative experimental MWIR metalenses and meta-optical imaging systems.*

| Reference | Architecture & Material | Wavelength (μm) | Aperture / EFL / $F/\#$ | Full FOV | Focusing / Diff. Efficiency | Passive Thermal Imaging |
| --- | --- | --- | --- | --- | --- | --- |
| **Zhang et al. [14]** | Singlet (PbTe Huygens on $CaF_2$) | 5.2 (narrowband) | 1.0 mm / 0.5 mm / $F/0.5$ | On-axis ($\sim 0^\circ$) | 75% (focusing) | No |
| **Zuo et al. [15]** | Singlet ($a$-Si on $CaF_2$) | 4.0 (narrowband) | 1.0 mm / 1.0 mm / $F/1.0$ | On-axis ($\sim 0^\circ$) | 78% (transmission) | No |
| **Shih & Renshaw [28]** | Hybrid refractive + metasurface (Si) | 3.5–4.5 | 25 mm / 25 mm / $F/1.0$ | $20^\circ$ | $\sim$ 55–65% | Yes (bulk hybrid lens) |
| **Wei et al. [30]** | 5×5 metalens array (Si on Sapphire) | 3.9 (narrowband) | 10 mm / 2 mm / $F/5.0$ | $120^\circ$ | 94% (transmission), 72% (focusing), both simulated | Yes (not tested experimentally) |
| **This Work** | Monolithic singlet (CSi landscape) | 3.83–4.23 | 1.67 mm stop (3.2 mm lens) / 6.0 mm / $F/3.6$ | $30^\circ$ | $\sim$ 60% effic. ($\sim$ 85% focusing) | Yes (ambient self-emission) |

As summarized in Table 1, with the exception of the recent work by Wei et al. [30], prior experimental MWIR metalenses have either been restricted to on-axis operation with small apertures [14,15] or relied on bulky refractive–metasurface hybrid assemblies to achieve wide-angle broadband imaging [28]. In contrast, our monolithic CSi metalens operates at application-relevant parameters (6 mm EFL, $F/3.6$, $30^\circ$ FOV) on a single wafer without foreign substrates or multi-element refractive correctors. Unlike the metalens array concept [30], our design is directly suited for integration in a cooled MWIR camera dewar.

A second key contribution of this work is the off-the-shelf characterization framework that resolves cold-stop vignetting and 300 K stray-background flooding in MWIR metalens testing.

By pairing an infinity-corrected microscope assembly with a commercial ZnSe pupil-imaging relay lens, we optically conjugated the metalens aperture stop onto the internal cold stop of a cooled FLIR Neutrino LC camera. While minor quantitative differences between simulated and measured MTF and Strehl ratios arise from optomechanical alignment tolerances, laser mode fluctuations, and subtle micro-vibrations from the camera's Stirling cryocooler, the experimental PSFs and MTFs closely track Zemax predictions across all field angles up to $15^\circ$. Most importantly, the system successfully captured passive thermal video of ambient-temperature scenes relying exclusively on natural thermal emission [Figure 6]. Future designs can further extend spectral bandwidth and off-axis MTF by incorporating multi-resonance dispersion-engineered meta-atoms, employing inverse-design methods, or applying lightweight computational deconvolution, accelerating the adoption of scalable wafer-level CSi flat optics in next-generation cooled MWIR sensors.

# 6 Materials and Methods

The CSi metalens was fabricated utilizing a top-down nanolithography approach. A double-side polished silicon substrate was spin-coated with a positive-tone electron-beam resist (CSAR 62, AR-P 6200.13, ALLRESIST GmbH) to achieve a nominal film thickness of approximately 300 nm. Then, the sample was soft baked on a 150 °C hot plate for 60 s.

The structural layout of the metasurface was defined using a high-resolution electron-beam lithography (EBL) system (ELS-G100, Elionix) operating at an accelerating voltage of 100 kV. The exposed resist was subsequently developed in an amyl acetate-based developer (AR 600-546, ALLRESIST GmbH) for 60 s, quenched in isopropyl alcohol (IPA) for 30 s and dried under a stream of nitrogen gas.

To create a highly selective hard mask for the subsequent pattern transfer, a 110 nm aluminum layer was deposited via electron-beam evaporation at a deposition rate of 5 Å/s and a base pressure of $8 \times 10^{-7}$ Torr. A standard lift-off process was then performed by immersing the sample in heated N-methyl-2-pyrrolidone (NMP) at 85 °C, followed by rinsing in IPA, deionized (DI) water and N2 drying.

The defined aluminum pattern served as a hard mask for the anisotropic etching of the silicon substrate to a depth of 2.75 µm. The dry etching was executed in an inductively coupled plasma reactive-ion etching (ICP-RIE) system (Plasmalab System 100, Oxford Instruments) using a fluorine-based gas mixture of $SF_6$ (sulfur hexafluoride) and $C_4F_8$ (octafluorocyclobutane). The residual aluminum hard mask was selectively stripped using a commercial wet etchant (Aluminum Etch 80-15-3-2 CMOS, J.T.Baker), gently rinsed in DI water, transferred into a beaker of IPA, and dried under a gentle stream of $N_2$.

# 7 Conclusion

In this work, we demonstrated a monolithic crystalline silicon (CSi) Chevalier landscape metalens operating across $3.83–4.23\ \mu$m alongside an accessible, off-the-shelf characterization pipeline for cooled mid-wave infrared (MWIR) cameras. By placing a displaced aperture stop ahead of the metasurface, the design balances off-axis monochromatic and lateral chromatic aberrations across a $30°$ full field of view ($F/3.6$, $6$ mm focal length) while aligning naturally with the internal cold stop of a cooled detector dewar. Complementary pupil-imaging relay microscopy built entirely from catalog optics suppresses $300$ K stray background and eliminates cold-stop vignetting, enabling quantitative spatial and spectral characterization as well as passive thermal imaging of ambient scenes via their self-emission. Looking ahead, directly integrating the metalens into a cooled dewar assembly and incorporating dispersion-engineered meta-atoms will further boost optical efficiency and broadband image sharpness for compact, wafer-scalable MWIR sensing platforms.

# Acknowledgments

The authors used AI tools to produce the graphics of Figure 1(a, b).

# Funding

This work was supported by the Israel Innovation Authority.

# Author contributions

All authors have accepted responsibility for the entire content of this manuscript and consented to its submission to the journal, reviewed all results and approved the final version of the manuscript. JE and UL developed the design concept. JE developed the testing concept.

RM developed the code, performed the simulations, experiments and data analysis. NM performed the fabrication. RM prepared the manuscript with contributions from all co-authors.

# Conflict of interest

The authors declare no conflict of interest.

# Data availability

The datasets generated and/or analyzed during the current study are available from the corresponding author upon reasonable request.

# Flat Optics for Cooled Infrared Dewars: A Wide-Field-of-View Crystalline Silicon Metalens for MWIR Thermal Imaging - Supplementary

**R. Mazurski[1], J. Engelberg[2], N. Mazurski[1], and U. Levy[1,]***

*[1]Department of Applied Physics, The Faculty of Science, The Hebrew University of Jerusalem, Jerusalem, Israel, 9190401*
*[2]Department of Electro-optics and Applied Physics, Jerusalem College of Technology, Jerusalem, Israel, 9116001*
*ulevy@mail.huji.ac.il

## 1 Phase Function and Stop Location Optimization

In their analysis of a monochromatic diffractive lens defined by a purely quadratic phase profile $\phi(r) = Ar^2$, Buralli and Morris determined that the optimal aperture stop is located exactly at the front focal plane of the diffractive element [1]. This specific configuration achieves perfect correction of all off-axis third-order aberrations, with the sole exception of distortion, which alters image geometry but does not degrade optical resolution. However, by introducing higher-order phase coefficients $\phi(r) = Ar^2 + Br^4 + Cr^6 + \cdots$ into the design, the correction of monochromatic aberrations can be significantly enhanced even when the stop is positioned closer to the lens. This improvement is quantitatively demonstrated in Figure S1, which contrasts the modulation transfer function (MTF) of a standard quadratic-phase metalens with one utilizing a high-order polynomial phase profile. Both systems were designed and simulated for monochromatic illumination at 4 µm using Code V optical design software.

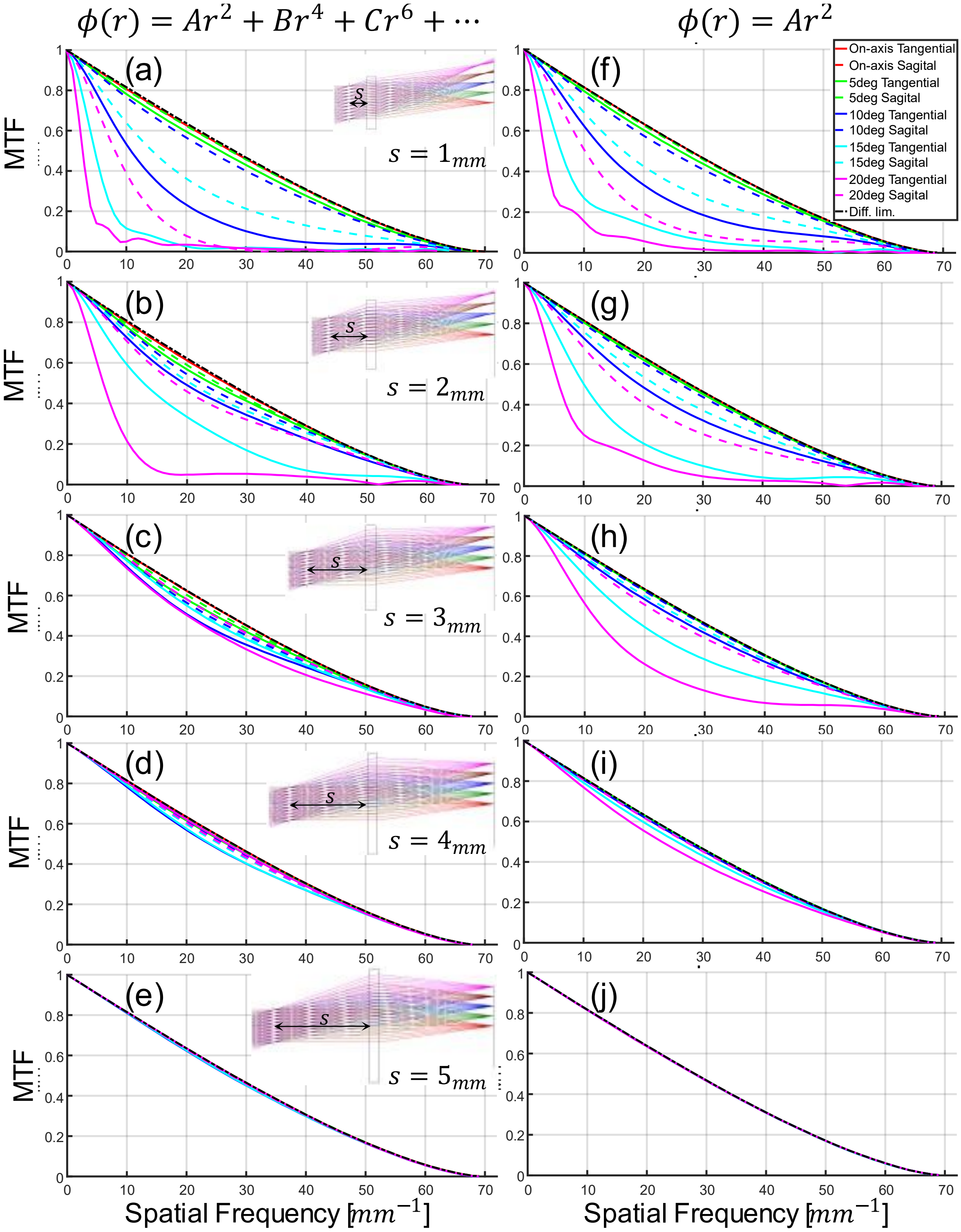

*Figure S1: Monochromatic MTF at different stop distances for our 6mm focal length F/3.6 metalens: comparison between quadratic and high-order phase functions. (a-e) MTF for optimized high-order phase using 4 coefficients, at stop distances of 1-5 mm from the metalens respectively. (f-j) MTF for a quadratic phase, for the same stop distances. The insets show the design layout for the different stop distances presented in each row.*

For a monochromatic metalens, the optimal stop location remains at the front focal plane, but moving the stop closer to the lens can significantly shorten the optical system—reducing its length by about $25\%$—with negligible performance loss, as in **שגיאה! מקור ההפניה לא נמצא.**(c) using high-order coefficients for the phase function. In the polychromatic case, the optimal stop is expected to be even closer to the metalens, since reducing the stop distance helps minimize lateral chromatic aberration. This is most evident in the extreme case of a purely chromatic metalens, where the best stop position moves quite close to the lens to best balance lateral chromatic aberration and monochromatic off-axis aberrations.

Code V simulations were performed for the designs of Figure S1(a-c) with two additional intermediate stop distances at 1.5 and 2.5 mm, using $21$ equally spaced and weighted wavelengths spanning 3.8-4.2 μm. The results presented in **שגיאה! מקור ההפניה לא נמצא.** show that for a chromatic metalens, the optimal stop position—determined from the Strehl ratio at $15°$ FOV—shifts closer to the lens, from 3 mm to about 2 mm. Although it is not easy to observe in the PSF and MTF plots of **שגיאה! מקור ההפניה לא נמצא.**, it is clearly indicated by the numerical Strehl ratio values. Performance variations near the optimum are small, but the PSFs reveal a transition from lateral chromatic aberration–limited performance at 3 mm (horizontally elongated PSF) to coma-limited performance at 1 mm (comatic PSF).

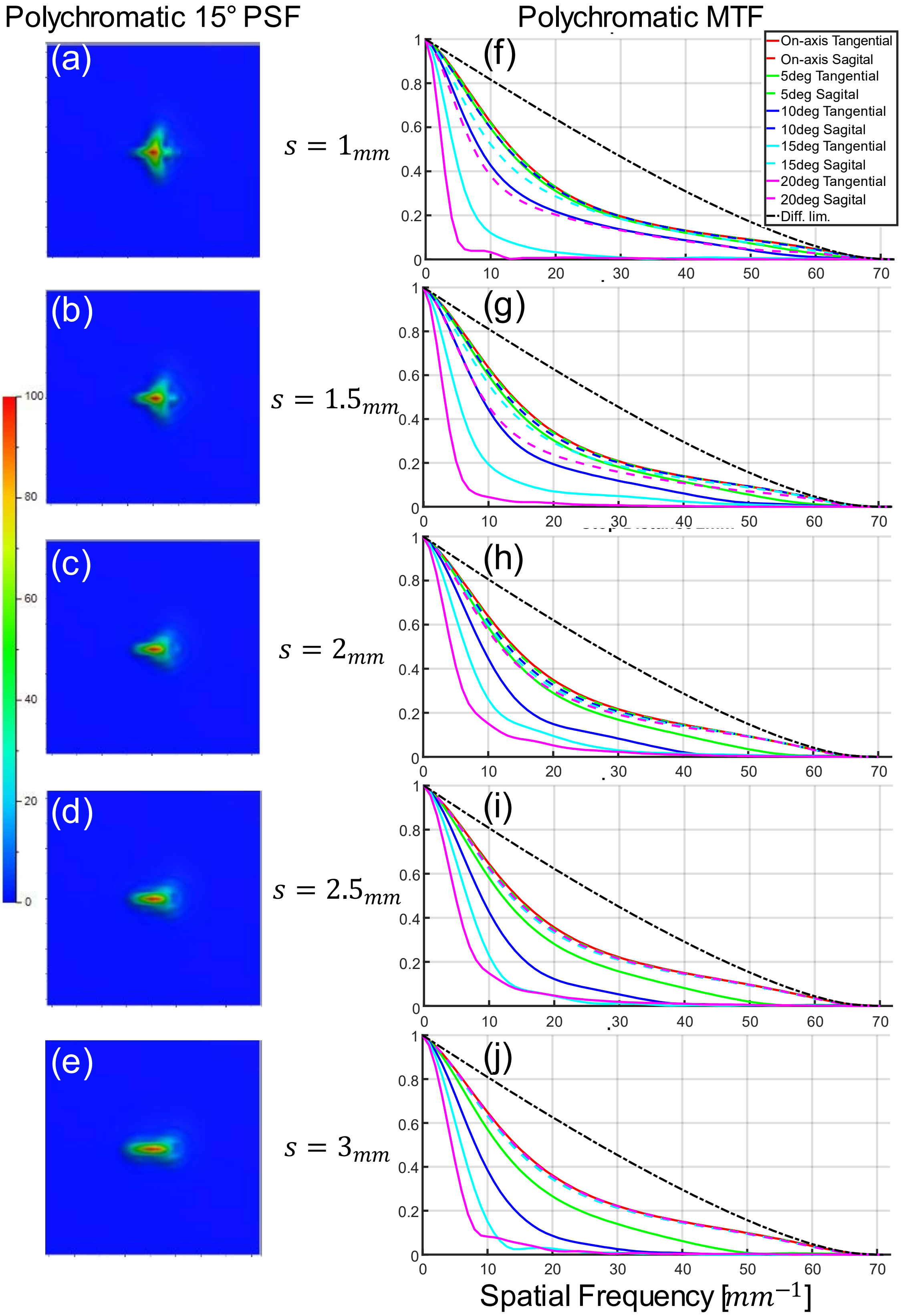

*Figure S2: Polychromatic ($3.8 - 4.2\ \mu m$) MTFs and PSFs for different stop locations. (a-e) Polychromatic PSFs at $15°$ normalized to 100 at the peak. (f-j) Polychromatic MTFs at different field points; solid lines denote tangential MTFs, and dashed lines denote sagittal MTFs. Each row corresponds to a different stop distance (s). The optimum Strehl ratio is obtained at stop distance of 2 mm.*

# 2 PSF Test Setup

To characterize the field-dependent point spread function (PSF) of the fabricated metalens, a custom optical measurement setup was developed, as presented in Figure S3. To isolate the intrinsic aberrations of the metalens from those of the collection system, the microscope was configured to operate strictly on-axis for all field angles. This was achieved by laterally translating (decentering) the metalens under test relative to the microscope’s optical axis, ensuring the collected light entered the microscope on-axis and minimizing system-induced aberrations. While the off-axis illumination still introduces minor pupil wander across the aperture of the objective lens, its impact on the experimental results remains negligible. As demonstrated by the data, this effect does not alter the overarching performance trends, thereby validating the reliability of this approach using standard commercial off-the-shelf components.

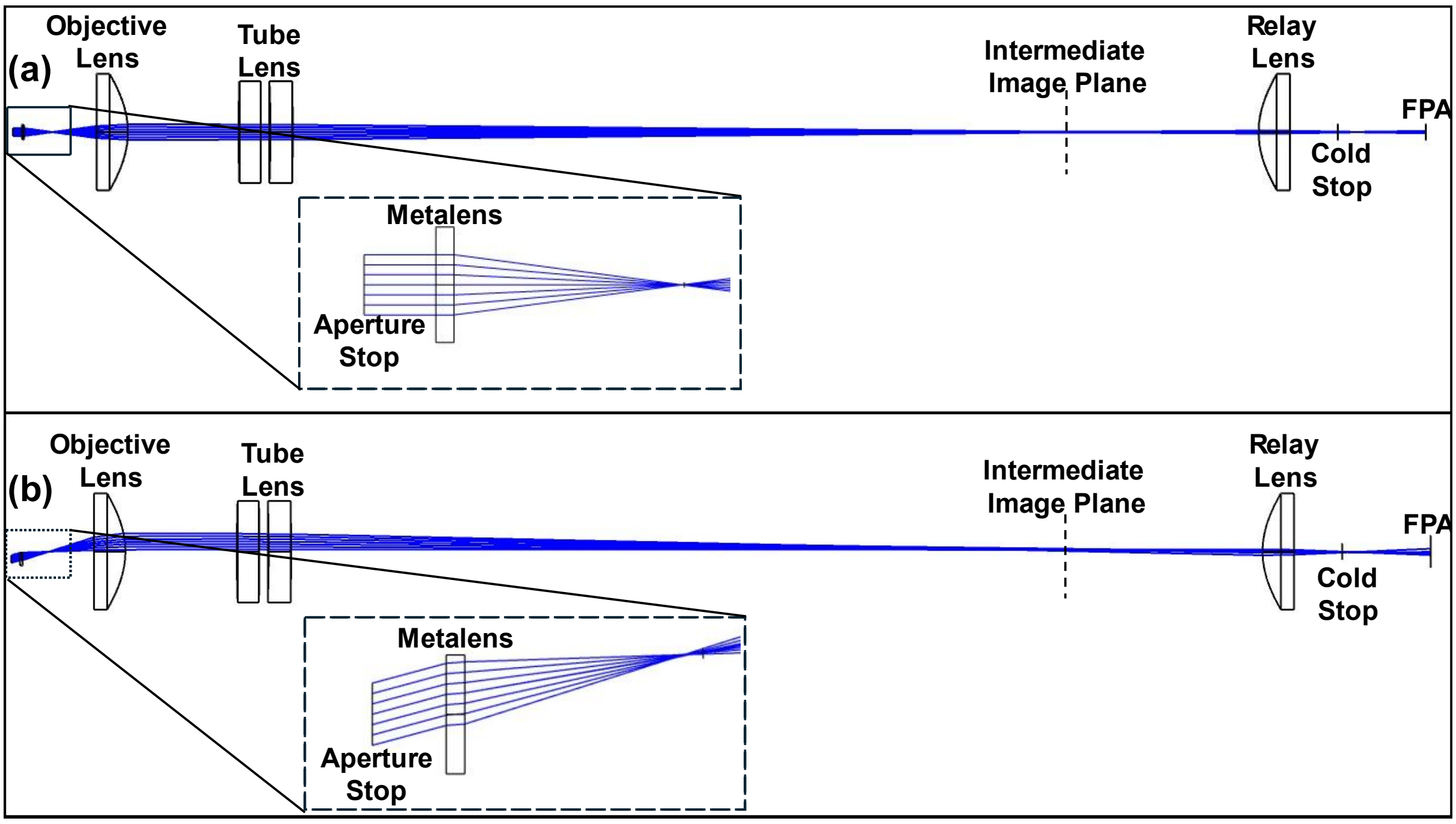

*Figure S3: (a, b) Measurement system layout on- and off-axis, respectively. Insets show the removed aperture stop and the metalens focusing the light to a PSF, which is then imaged by the microscope relay system onto the FPA, through the relay lens used for pupil imaging.*

One can see the pupil wander on the surface of the metalens in the inset of Figure S3(b). The off-axis angle results in a PSF located above the metalens optical axis, which requires decentering of the microscope system relative to the metalens. Although the PSF lies on the optical axis of the microscope system, the chief ray arrives at an angle, causing the rays to enter the objective lens off-center (i.e., away from the center of the aperture). This introduces slight discrepancies between the expected standalone performance and that measured by the microscope system. Next, we validated the measurement system theoretically by comparing the simulated performance with and without the microscope system, as shown in Figure S4.

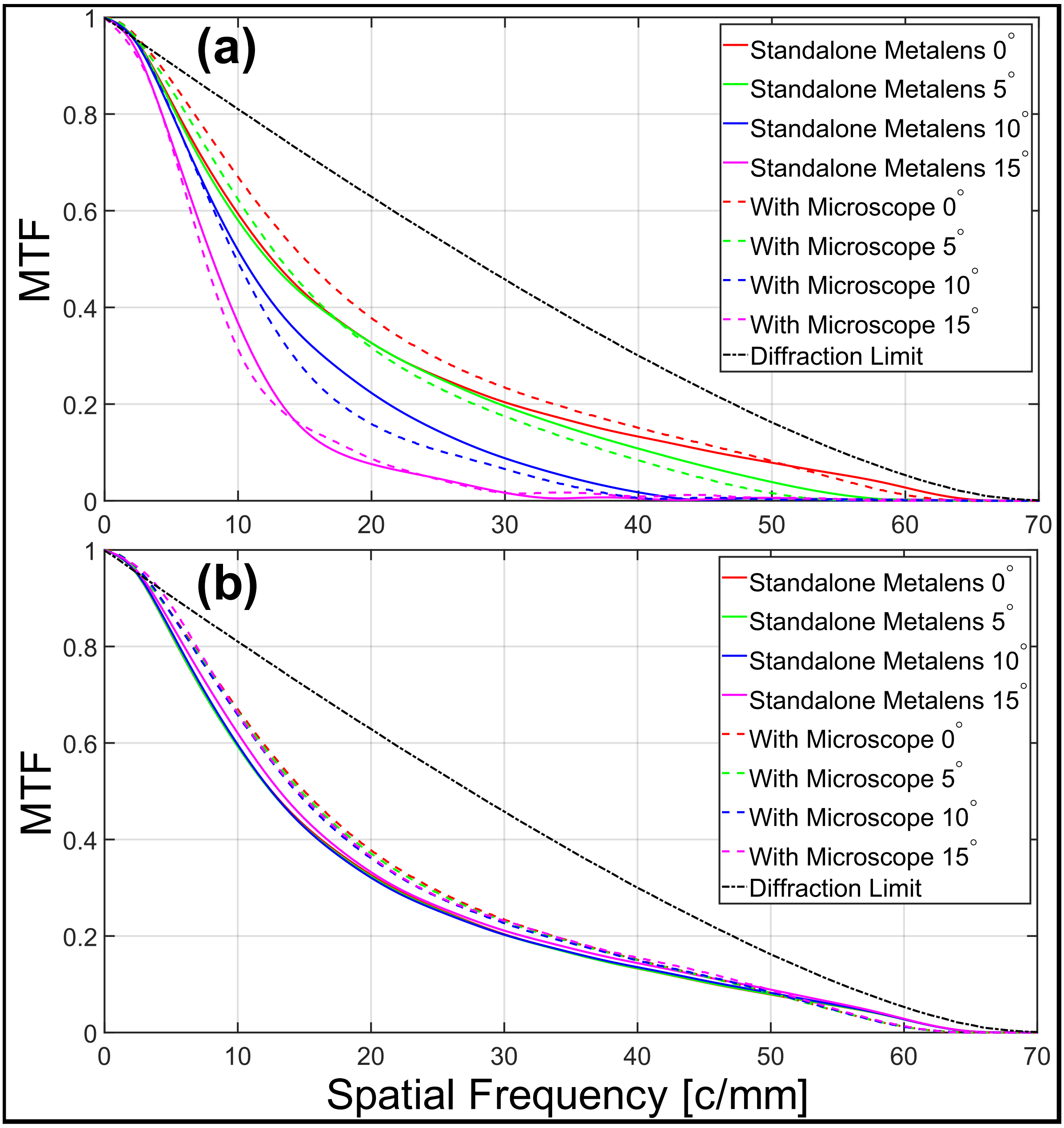

*Figure S4: Comparison between Zemax simulation of (a) tangential and (b) sagittal MTFs of standalone metalens (solid) and the metalens combined with the microscope system (dashed).*

As can be seen, the effect of the measurement system is negligible and the actual metalens performance can be accurately measured. The full lens data of the measurement system are shown in Figure S5.

| | Surface Type | Comment | Radius | Thickness | Materia | Coating | Clear Sem | Chip | Mech Ser | Conic | TCE |
|---|---|---|---|---|---|---|---|---|---|---|---|
| 0 | OBJEC Standard | | Infinity | Infinity | | | 0.000 | 0.0... | 0.000 | 0.000 | 0.0... |
| 1 | Coordinate Break | | | 0.000 | - | | 0.000 | - | - | | - |
| 2 | Coordinate Break | | | 0.000 P | - | | 0.000 | - | - | | - |
| 3 | STOP Standard | Removed Aperture Stop | Infinity | 2.000 | | | 0.835 | 0.0... | 0.835 | 0.000 | 0.0... |
| 4 | Standard | S-ILICON glass unknown: use Mode | Infinity | 0.500 | SILI... | | 0.835 | 0.0... | 1.600 | 0.000 | - |
| 5 | (aper) Binary 2 | Metalens | Infinity | 6.000 | | | 1.600 U | 0.0... | 1.600 | 0.000 | 0.0... |
| 6 | Coordinate Break | | | 0.000 | - | | 0.000 | - | - | | - |
| 7 | Standard | | Infinity | 10.006 V | | | 0.068 | 0.0... | 0.068 | 0.000 | 0.0... |
| 8 | (aper) Standard | | Infinity | 7.000 | ZNSE | THOREBAF2 | 12.700 U | 0.0... | 12.700 | 0.000 | - |
| 9 | (aper) Even Asphere | Objective Lens: AL72512-E | -18.252 | 9.857 | | THOREBAF2 | 12.700 U | 0.0... | 12.700 | -0.981 | 0.0... |
| 10 | Standard | | Infinity | 15.000 | | | 1.803 | 0.0... | 1.803 | 0.000 | 0.0... |
| 11 | (aper) Standard | S-ILICN glass unknown: use Model | 355.472 | 5.000 | SILI... | | 11.125 U | 0.0... | 11.125 | 0.000 | - |
| 12 | (aper) Standard | 11-13: Tube Lens - Ach Doublet | -814.872 | 2.113 | | | 11.125 U | 0.0... | 11.125 | 0.000 | 0.0... |
| 13 | (aper) Standard | GERMMW glass unknown: use Mod... | -291.112 | 5.000 | GER... | | 11.125 U | 0.0... | 11.125 | 0.000 | - |
| 14 | (aper) Standard | | -553.185 | 216.756 | | | 11.125 U | 0.0... | 11.125 | 0.000 | 0.0... |
| 15 | (aper) Even Asphere | Relay Lens: AL72512-E | 18.252 | 7.000 | ZNSE | THOREBAF2 | 12.700 U | 0.0... | 12.700 | -0.981 | - |
| 16 | (aper) Standard | | Infinity | 10.797 | | THOREBAF2 | 12.700 U | 0.0... | 12.700 | 0.000 | 0.0... |
| 17 | Standard | Cold stop | Infinity | 19.710 | | | 1.770 U | 0.0... | 1.770 | 0.000 | 0.0... |
| 18 | IMAGE Standard | | Infinity | - | | | 1.211 | 0.0... | 1.211 | 0.000 | 0.0... |

| | Diffra | 2nd O | 4th Orde | 6th Order Te | 8th O | 10th | 12th | 14th | 16th | Maxim | Norm | Coeff. on p | Coeff. on | Coeff. on | Coeff. |
|---|---|---|---|---|---|---|---|---|---|---|---|---|---|---|---|
| 0 | | | | | | | | | | | | | | | |
| 1 | | 0.0... | 0.000 | 0.000 | 0.0... | 0.0... | 0 | | | | | | | | |
| 2 | | 0.0... | 0.000 | 0.000 | 0.0... | 0.0... | 0 | | | | | | | | |
| 3 | | | | | | | | | | | | | | | |
| 4 | | | | | | | | | | | | | | | |
| 5 | 1.0... | 0.0... | 0.000 | 0.000 | 0.0... | 0.0... | 0.0... | 0.0... | 0.0... | 4 | 1.0... | -129.591 | 7.069 | -3.927 | 0.628 |
| 6 | | 0.0... | 0.000 | 0.000 | 0.0... | 0.0... | 0 | | | | | | | | |
| 7 | | | | | | | | | | | | | | | |
| 8 | | | | | | | | | | | | | | | |
| 9 | | -0.... | 1.23... | 9.076E-09 | -0.... | -0.... | -0.... | -0.... | -0.... | | | | | | |
| 10 | | | | | | | | | | | | | | | |
| 11 | | | | | | | | | | | | | | | |
| 12 | | | | | | | | | | | | | | | |
| 13 | | | | | | | | | | | | | | | |
| 14 | | | | | | | | | | | | | | | |
| 15 | | 0.0... | -1.23... | -9.076E-09 | 0.0... | 0.0... | 0.0... | 0.0... | 0.0... | | | | | | |
| 16 | | | | | | | | | | | | | | | |
| 17 | | | | | | | | | | | | | | | |
| 18 | | | | | | | | | | | | | | | |

*Figure S5: Measurement setup lens data from Zemax simulation software. The data includes the metalens under test and the MWIR camera layout up to the FPA (image surface). The light enters the metalens through the polished Si substrate at surface 4, while the required phase function is defined by the coefficients at surface 5.*

Notably, in the optical layout shown in Figure S3, optimizing the image plane location for minimum root-mean-square (RMS) wavefront error results in ray convergence near the cold stop rather than directly on the FPA. This shift occurs due to residual spherical aberration, which causes the plane of optimal RMS wavefront error to deviate from the spatial location of minimum geometric spot size. Intentionally adjusting the metalens-to-microscope distance to visually align the ray crossover onto the FPA degrades image quality, as reflected by the reduction in the Strehl ratio (PSF peak values in Figure S6).

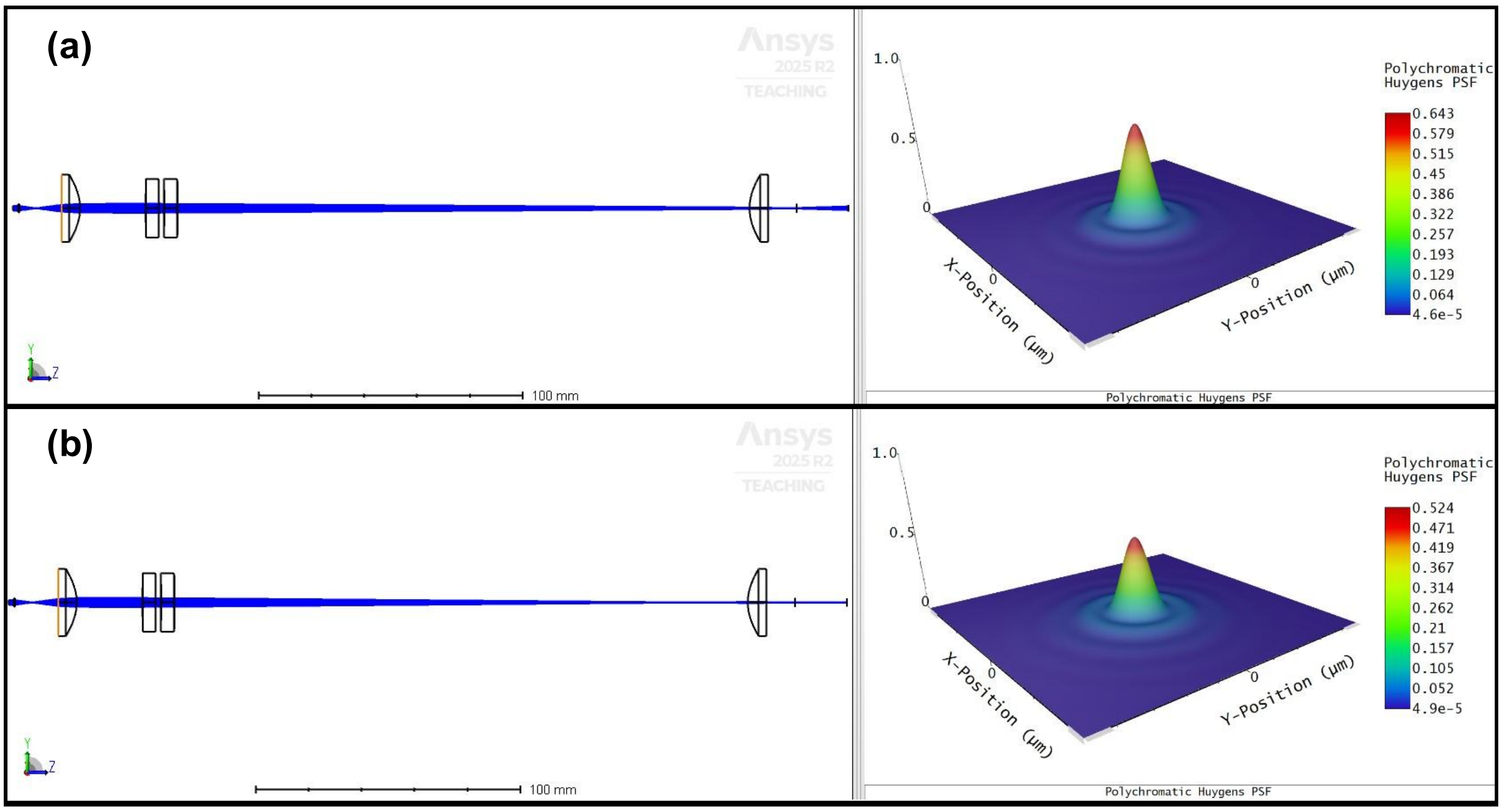

*Figure S6: Impact of residual spherical aberration on optical focus and PSF performance. (a) Optical system layout (left) and corresponding PSF (right) at the optimal focal position, optimized for minimum RMS wavefront error. (b) Optical layout (left) and PSF profile (right) following a manual axial displacement of the microscope system relative to the metalens to force visual ray convergence onto the image plane (FPA).*

# 3 Imaging Test Setup

To visualize the performance of the fabricated metalens, we designed a relay system that images the focal plane of the metalens onto the FPA of the MWIR camera. This was necessary to overcome the mechanical housing constraints that require a longer distance than the metalens focal length (which was designed for in-dewar operation). The layout, lens data and performance of the imaging setup are shown in Figure S7.

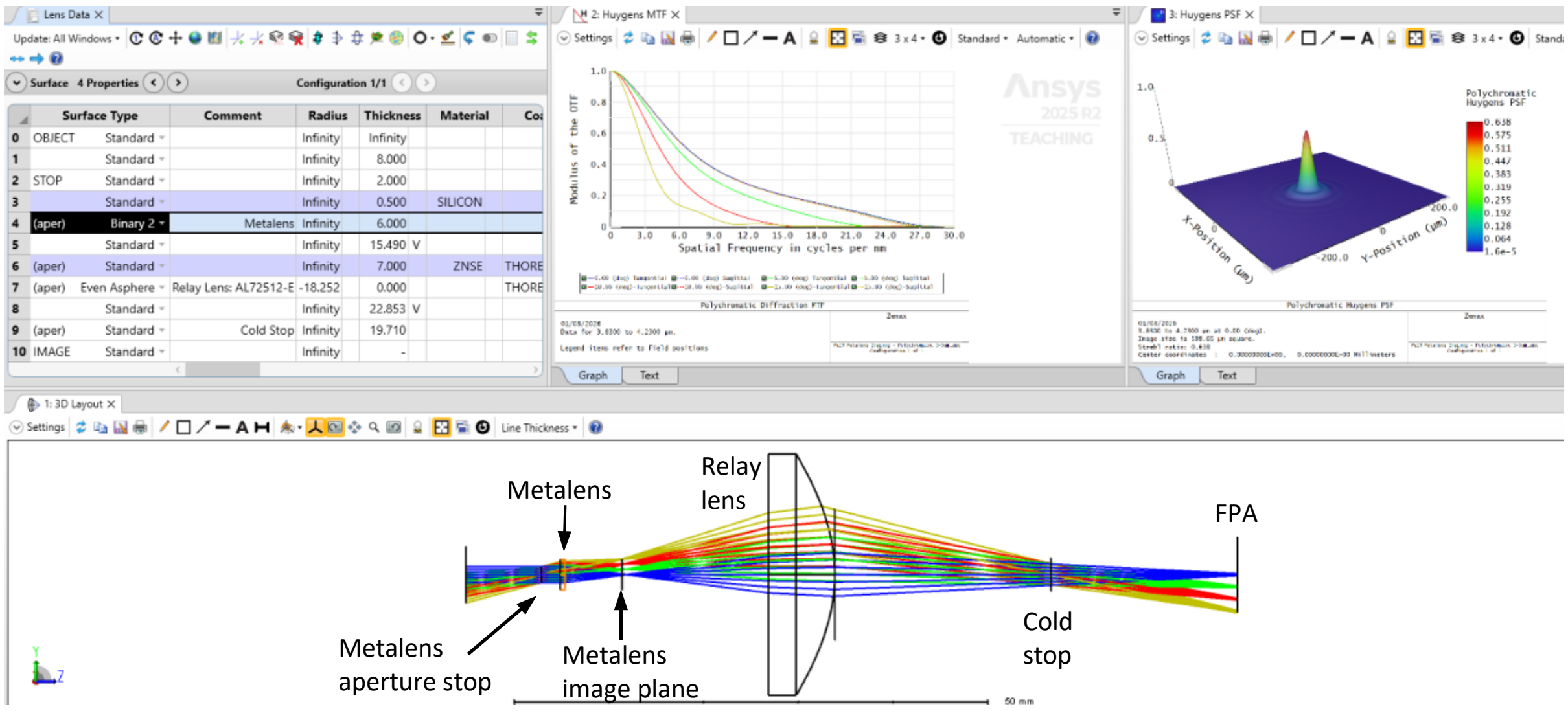

| | Surface Type | | Comment | Radius | Thickness | | Material | Coa |
|---|---|---|---|---|---|---|---|---|
| 0 | OBJECT | Standard | | Infinity | Infinity | | | |
| 1 | | Standard | | Infinity | 8.000 | | | |
| 2 | STOP | Standard | | Infinity | 2.000 | | | |
| 3 | | Standard | | Infinity | 0.500 | | SILICON | |
| 4 | (aper) | Binary 2 | Metalens | Infinity | 6.000 | | | |
| 5 | | Standard | | Infinity | 15.490 | V | | |
| 6 | (aper) | Standard | | Infinity | 7.000 | | ZNSE | THORE |
| 7 | (aper) | Even Asphere | Relay Lens: AL72512-E | -18.252 | 0.000 | | | THORE |
| 8 | | Standard | | Infinity | 22.853 | V | | |
| 9 | (aper) | Standard | Cold Stop | Infinity | 19.710 | | | |
| 10 | IMAGE | Standard | | Infinity | - | | | |

*Figure S7: Imaging relay system data and performance. Lens data (top left), MTFs at multiple field angles (top middle), on-axis PSF (top right) and system layout (bottom).*

As demonstrated by the layout and performance metrics in Figure S7, the relay imaging system preserves the intrinsic optical quality of the standalone metalens (Figure S4). Accounting for the spatial frequency scaling introduced by system magnification, the MTF curves match closely, and the on-axis Strehl ratio deviates negligibly from that of the isolated metalens. Crucially, the relay lens effectively fulfills two functions: projecting the metalens focal plane onto the focal plane array (FPA) and imaging the front aperture stop onto the camera’s internal cold stop.